\documentclass[twocolumn,amsmath]{aastex702}

\newcommand{\kms}{\ensuremath{\mathrm{km\,s^{-1}}}}
\newcommand{\Ha}{H$\alpha$}
\newcommand{\Hb}{H$\beta$}
\newcommand{\Hg}{H$\gamma$}
\newcommand{\MgII}{\ion{Mg}{2}}
\newcommand{\OIII}{[\ion{O}{3}]}
\newcommand{\J}{J0841}
\providecommand{\dodoi}[1]{doi:~\href{https://doi.org/#1}{\nolinkurl{#1}}}

\shorttitle{Correlated Variability in J0841+4825}
\shortauthors{Tao}

\begin{document}
\hypersetup{pdfauthor={Yu Tao},pdftitle={Revisiting the Dual-quasar Classification of J0841+4825: Correlated Gaia DR4 Variability and Line-dependent Flux Ratios from JWST}}

\title{Revisiting the Dual-quasar Classification of J0841+4825: Correlated Gaia DR4 Variability and Line-dependent Flux Ratios from JWST}

\author[gname=Yu,sname=Tao]{Yu Tao}
\affiliation{School of Physics and Telecommunication Engineering, Shaanxi University of Technology, Hanzhong, Shaanxi 723001, China}
\email[show]{aaagalaxy@outlook.com}
\correspondingauthor{Yu Tao}

\begin{abstract}
The two components of the $z=2.95$ quasar J0841+4825 are separated by $0\farcs458$, corresponding to 3.5~kpc if they form a physical pair. We use Gaia Data Release 4 epoch images to test whether they vary independently. Over 13 visits spanning five years, the two light curves track each other closely ($r=0.945$). The fainter component varies by 0.47~mag, while the standard deviation of the magnitude difference is only 0.050~mag. The correlation persists in the six visits with separate readout windows. Models of light leaking from the brighter component into the fainter one fail to reproduce the observed amplitude and correlation. In archival JWST/NIRSpec spectra, the A/B flux ratio falls from 1.63--1.86 in the continuum to 1.00--1.17 in the cores of four broad emission lines. The ratio is higher in the wings of \Ha\ than in its core in all six exposures least affected by microshutter leakage. These spectral differences are consistent with microlensing but can also arise in two quasars with different broad-line profiles. The correlated variability favors a gravitationally lensed quasar over two independently varying quasars. The Gaia sampling leaves the time delay unresolved, and the JWST/NIRCam images do not establish the presence of a deflector.
\end{abstract}

\section{Introduction}\label{sec:intro}

The two components of SDSS J0841+4825 (hereafter \J) lie $0\farcs458$ apart at $z=2.95$. Both a 3.5~kpc quasar pair and a gravitational lens could account for their nearly identical redshifts. In a search combining Gaia astrometry and Hubble Space Telescope (HST) imaging, \citet{Shen2021} found that the continuum flux ratio differed from the broad-line ratios. They slightly favored a physical pair, since a lens would require differential magnification. The wider survey is described by \citet{Chen2022}.

\citet{Mannucci2022} classified \J\ as a dual active nucleus on the basis of emission features seen only in the fainter HST/STIS spectrum. Higher signal-to-noise Gemini spectra did not confirm this difference \citep{Chen2025}. \citet{Gross2025} tentatively retained the dual classification. Their F160W fit included a third component near the southern nucleus, but placing a deflector there required a large external shear.

\J\ is the only observed system in the $0\farcs4$ bin of \citet{Shen2023}, with a completeness weight of about eight. Their counts include both lenses and physical pairs. The distinction enters when inferring the abundance of dual quasars.

Two images of a lensed quasar should repeat the same intrinsic variations with a time delay. Gaia Data Release 4 \citep[DR4,][]{Gaia2016,GaiaDR4} makes this test possible for close pairs \citep{GaiaDelay,Galluccio2026}. For \J, the dedicated GravLens catalog lists a single component, whereas the main Gaia catalog resolves two sources. We use the individual readout windows to measure both light curves and estimate how much light from A enters the measurement of B.

We denote the brighter northwestern component by A and the southeastern component by B. Flux ratios are A/B. Gaia magnitudes are on the Vega system and other magnitudes are AB. We adopt a flat cosmology with $H_0=70$~\kms~Mpc$^{-1}$ and $\Omega_m=0.3$.

\section{Observations and Measurements}\label{sec:data}

\subsection{Gaia DR4}\label{sec:gaia}

The DR4 source identifiers are 1014867649257251712 for A and 1014867653552257024 for B. Of the 35 transits with matching transit identifiers, 14 carry the \texttt{blended} flag \citep{Fabricius2026}. The other 21 have identical pixel samples for A and B and carry the \texttt{multipeak} flag. We fit each such window once. We required the predicted peaks to be at least 2.8 along-scan samples apart and each center to lie at least one sample inside the window, with at least five usable CCDs and three comparison stars. Twelve shared windows passed these cuts.

Eight additional transits provided separate windows. We paired unblended, single-peak detections within 0.001~day, requiring at least five CCDs each for astrometry and photometry and a $G$-band flux signal-to-noise ratio of at least 10 for both components. No retained transit was flagged as blended.

We modeled the line-spread function with a Moffat profile fitted to field stars (FWHM 100~mas, $\beta=3.361$). In shared windows we fitted two amplitudes at fixed positions and a constant background. In separate windows we masked the region within 3.2 pixels of the other peak and fitted one amplitude and a background. We took the median amplitude over CCDs and set a relative zero point with up to seven field stars. We averaged magnitudes within groups of consecutive transits separated by at most one day. The resulting 13 visits span 2014 December 5 to 2019 December 11.

The internal errors in Figure~\ref{fig:gaia} combine a delete-one CCD jackknife with the zero-point uncertainty. We removed the same CCD for both peaks in a shared window and included the common zero point in the covariance. Short-interval repeats provide a separate estimate of the noise for the predictive test in Section~\ref{sec:var}.

\subsection{JWST/NIRSpec}\label{sec:nirspec}

JWST program GO-2654 (PI Y.~Ishikawa, observation 1) observed \J\ on 2023 April 20 with the NIRSpec integral field unit \citep{Boker2022}. Both G140M/F100LP and G235M/F170LP used nine dithers and 3282~s of exposure. We used the archived cubes with $0\farcs1$ spaxels, calibrated with pipeline version 3.0.0 \citep{Bushouse2026} and reference context \texttt{jwst\_1584.pmap}.

We fitted two point-spread functions (PSFs) in wavelength slices and centered $0\farcs185$ radius apertures on the median fitted positions for each grating. A straight line through the median $F_\nu$ in two sidebands defines the continuum (Table~\ref{tab:lines}). We integrated the continuum-subtracted spectra over $|v|<1000$~\kms\ to obtain the line cores, weighting $F_\nu$ by $\lambda^{-2}$ on the uniform wavelength grid.

We also measured the displacement of the core relative to the continuum from first moments along the Gaia A--B axis in a common $0\farcs55$ radius aperture. For two point sources separated by $D=457.7$~mas, the aperture ratios predict
\begin{equation}
\Delta x = D\left(\frac{1}{1+R_{\rm core}}-\frac{1}{1+R_{\rm cont}}\right),
\label{eq:shift}
\end{equation}
where positive shifts point toward B. For the ratios and shifts we resampled paired sideband residuals in blocks of three spectral channels over 3000 trials. We also varied the extraction and the continuum windows (Figure~\ref{fig:spec}).

\subsection{JWST/NIRCam}\label{sec:nircam}

Program GO-4204 (PI Y.-C.~Chen, observation 8) imaged \J\ on 2024 April 11 with NIRCam \citep{Rieke2023} in F115W, F200W, F277W, and F356W for 816~s per filter. We fitted two point sources and a local sky to the mosaics. The two quasars themselves constrain the PSF, represented by a radial spline with azimuthal harmonics. At the midpoint and 48 other positions within $0\farcs15$ of it, we fitted a circular de Vaucouleurs profile with $R_e=0\farcs2$ or $0\farcs4$ simultaneously with the PSF terms. We adopted the larger of the propagated pixel error and the error estimated from spatially correlated residuals. Pipeline outlier rejection removed pixels near the quasar peaks in F115W and F200W. We use only F277W and F356W to constrain a deflector.

\section{Results}\label{sec:results}

\subsection{Correlated Variability}\label{sec:var}

\begin{figure*}[t!]
\centering
\includegraphics[width=\textwidth]{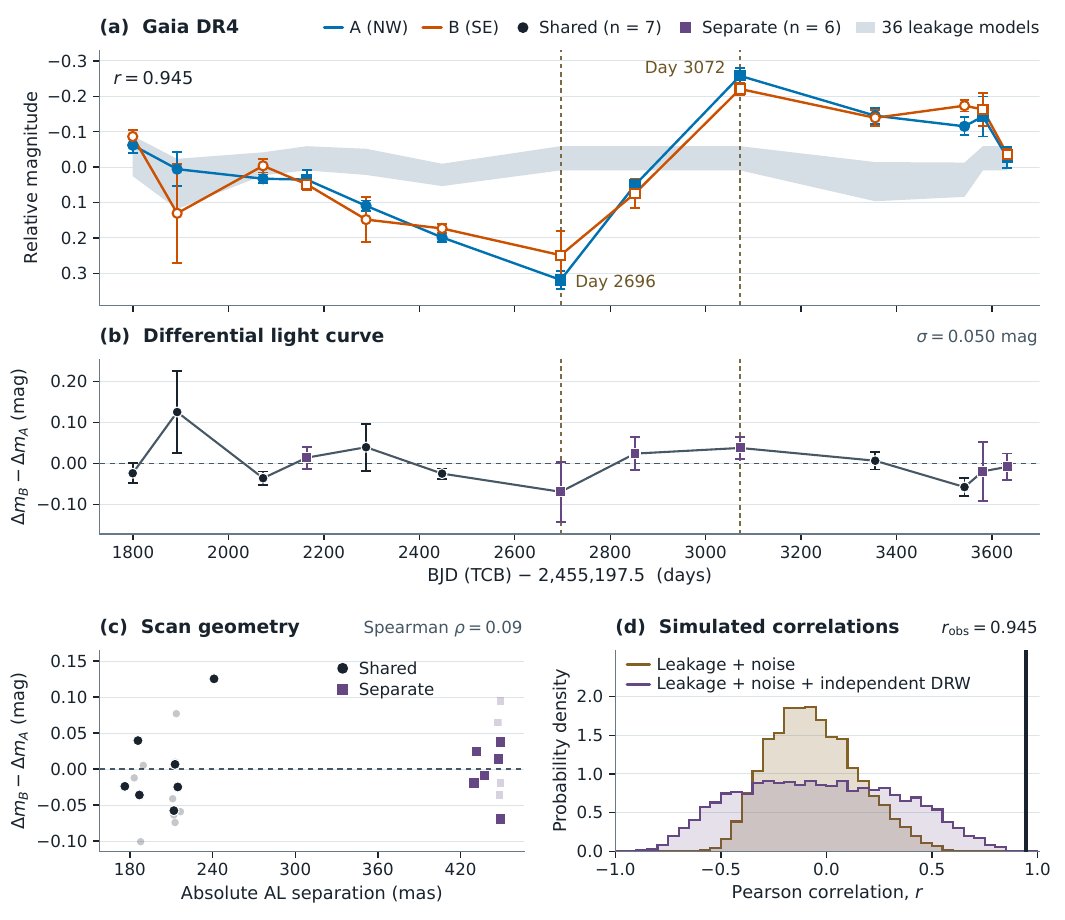}
\caption{Gaia DR4 light curves. (a) Visit means relative to each component's average. Circles mark shared windows, squares separate windows. The band spans 36 leakage models for constant B. Dashed lines mark two visits with nearly equal projected separations. (b) Differential magnitudes referenced to the separate-window median amplitudes. Bars show internal $1\sigma$ errors. (c) Differential magnitudes versus along-scan separation for transits (faint) and visits (solid). (d) Correlations from 12,000 simulations each of leakage plus noise (brown) and with independent variability added (purple, 600~days, 0.15~mag). The vertical line marks the observation. The data behind the figure include both components and the comparison pair J0749+2255.\label{fig:gaia}}
\end{figure*}

Both components faded between 2014 December and 2017 May, brightened by 2018 May, and then faded again (Figure~\ref{fig:gaia}). Their peak-to-peak amplitudes are 0.576 and 0.469~mag. The light curves correlate at $r=0.945$, and the changes between consecutive visits at $r=0.839$. Removing any one visit leaves $r\geq0.933$. The seven shared-window visits give $r=0.906$ and the six separate-window visits give $r=0.988$.

The standard deviation of $m_B-m_A$ is 0.050~mag. A constant fit with the internal errors gives $\chi^2=16.4$ for 12 degrees of freedom. These errors describe the stability of the individual CCD fits. They need not account for differences between transits, particularly for B. From the differences between successive transits within a visit, divided by $\sqrt{2}$, we estimate single-transit noise scales of 0.033 and 0.063~mag for A and B, respectively. Only seven short-interval differences enter these estimates.

\paragraph{Calibration.}
The published Gaia $G$ photometry gives $r=0.941$ over the same six separate-window visits. With no field-star correction, the window fits give $r=0.953$ for all 13 visits. Using disjoint sets of comparison stars for A and B gives $r=0.944$, or 0.934 after exchanging the sets. The correlation thus persists without a common photometric zero point. All these extractions share the underlying observations.

\begin{deluxetable*}{lcccccccc}
\tablecaption{Continuum and Emission-line Measurements \label{tab:lines}}
\tablewidth{0pt}
\tablehead{
\colhead{Line} & \multicolumn{2}{c}{A/B} & \colhead{$\Delta m$} & \multicolumn{2}{c}{Photocenter Shift (mas)} & \colhead{$\Delta v$} & \colhead{$r$} & \colhead{FWHM Ratio} \\
\cline{2-3} \cline{5-6}
\colhead{} & \colhead{Continuum} & \colhead{Core} & \colhead{(mag)} & \colhead{Measured} & \colhead{Predicted} & \colhead{(\kms)} & \colhead{} & \colhead{}
}
\startdata
\Ha & $1.732\pm0.009$ & $1.011\pm0.004$ & $0.585$ & $58.6\pm1.6$  & $60.1\pm0.8$ & $+18.7$ & 0.999 & $1.04$ \\
\Hb & $1.859\pm0.010$ & $1.113\pm0.009$ & $0.557$ & $51.9\pm2.0$  & $56.5\pm1.4$ & $+54$    & 0.995 & $1.09$ \\
\Hg & $1.775\pm0.013$ & $1.166\pm0.039$ & $0.456$ & $45.5\pm10.4$ & $46.4\pm4.4$ & $-30$    & 0.960 & $1.24$ \\
\MgII & $1.629\pm0.005$ & $0.998\pm0.010$ & $0.532$ & $51.8\pm2.6$  & $55.0\pm1.4$ & $+8$     & 0.994 & $1.07$ \\
\enddata
\tablecomments{Aperture radii are $0\farcs185$ for spectra and $0\farcs55$ for shifts. In row order, the adopted centers are 2.59545, 1.9229, 1.7169, and 1.1065~$\mu$m. Sidebands ($\mu$m) are 2.493--2.526 and 2.662--2.693, 1.874--1.891 and 1.9985--2.0080, 1.680--1.692 and 1.744--1.755, and 1.070--1.082 and 1.129--1.144. $\Delta m=2.5\log_{10}(R_{\rm cont}/R_{\rm core})$. The two shifts use the same photons. Only flux ratios and shifts carry conditional $1\sigma$ errors. The centroid difference $\Delta v$ (A minus B) and Pearson $r$ use net profiles within $|v|<3500$~\kms. FWHM ratios are A/B.}
\end{deluxetable*}

\paragraph{Light leakage.}
Both components went from their faintest to their brightest levels between two separate-window visits with projected separations of 449.3 and 449.0~mas (Figure~\ref{fig:gaia}(a)). Across all visits the rank correlation between projected separation and magnitude difference is $\rho=0.09$.

We projected the measured flux of A into the actual windows for B using 36 Gaussian or Moffat profiles with widths of 100--150~mas and centroid offsets of up to 0.1 sample. We kept the extraction profile fixed and assumed a constant intrinsic flux for B. The largest correlation in these models was 0.075, and the largest induced standard deviation was 41\% of the observed value for B. These tests constrain leakage for the adopted profiles. They cannot exclude all changes in the instrument response between transits.

\paragraph{A comparison pair.}
We tested whether the extraction can recover changes in the flux ratio of another close pair, J0749+2255 \citep{Chen2023,Ishikawa2025}. Its separation is similar ($0\farcs459$), but its A/B peak ratio is larger (4.61 versus 1.52). The two light curves correlate over 15 visits ($r=0.770$), yet $m_B-m_A$ has a standard deviation of 0.174~mag. Short-interval repeats give noise estimates of 0.030 and 0.080~mag for A and B. In the 11 separate-window visits, we find $r=0.729$, close to the value of 0.735 from the published Gaia $G$ magnitudes. The scatter in $m_B-m_A$ for these visits is 0.179~mag. When we imposed a constant flux ratio and resampled the CCD amplitude residuals with additional field-star residuals, only 4 of 12,000 trials reached this scatter. The extraction thus recovers a variable flux ratio at this separation. Differences in peak ratio and sampling prevent a direct comparison of leakage between the two pairs.

\paragraph{Independent variability.}
Quasar light curves contain red noise \citep{Kelly2009,MacLeod2010}. Among 30 field quasars paired in all 435 combinations, the largest $r$ was 0.869. These pairs reuse the same light curves. To test the particular sampling of \J, we held the observed A fixed and simulated independent damped random walks for B. The three pairs of observed-frame damping time and long-term rms were (200~days, 0.10~mag), (600~days, 0.15~mag), and (1200~days, 0.20~mag). We added leakage in flux using the profile that gave the largest induced scatter, then added noise estimated from the CCD amplitudes and comparison stars.

In each set of 12,000 trials, none reached both observed correlations while giving a magnitude-difference scatter no larger than observed and an rms for B at least half the observed value. The one-sided 95\% binomial upper limit for this joint event is $2.5\times10^{-4}$ per model. The simulations condition on A, omit target selection, and do not model a common time-dependent calibration error in both components.

\begin{figure*}[t!]
\centering
\includegraphics[width=0.93\textwidth]{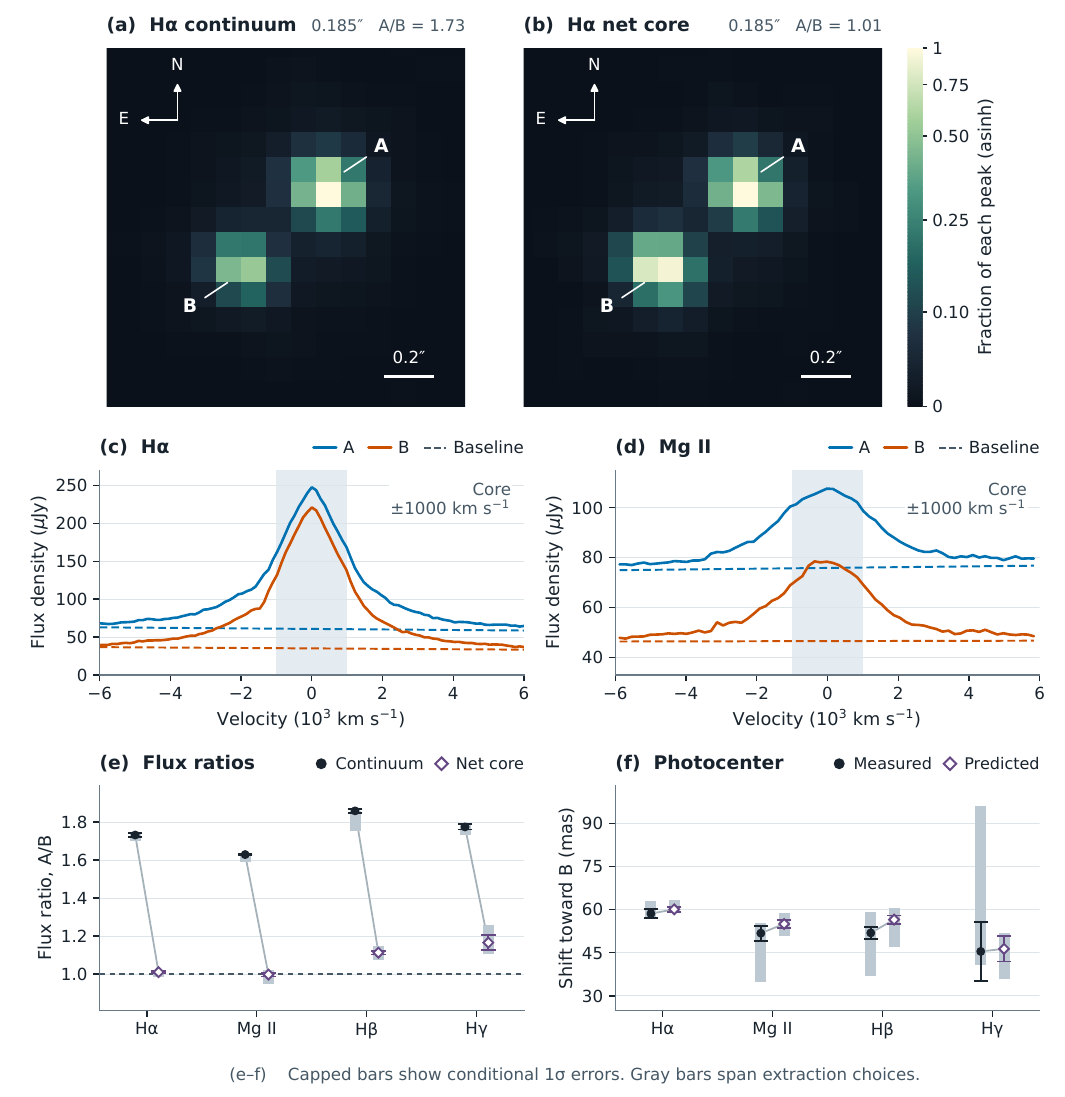}
\caption{NIRSpec flux ratios and photocenters. (a, b) \Ha\ continuum and net core, each scaled to its own peak with an asinh stretch. North is up and east is left. Labels give the spectral aperture and flux ratio. (c, d) Aperture spectra with fitted continua (dashed) and core windows (shaded). (e) Continuum (filled) and core (open) ratios. (f) Measured and predicted shifts toward B. Capped bars show conditional $1\sigma$ errors. Gray bars span three aperture radii and a PSF extraction with three sideband placements each. Moment apertures range from $0\farcs45$ to $0\farcs75$.\label{fig:spec}}
\end{figure*}

\paragraph{Predicting missing visits.}
We divided one light curve into four consecutive blocks and withheld one block at a time, keeping the other light curve complete. We compared two independent damped random walks with one shared process shifted by a delay of up to 150~days in either direction. We searched damping times of 150, 500, and 1500~days and rms amplitudes of 0.04, 0.09, 0.18, and 0.36~mag, independently for each source under the two-process model. In the shared model we stepped the delay by 5~days and allowed independent slow variations with a Gaussian covariance kernel of width 900~days and rms 0, 0.08, or 0.20~mag. Both models use the short-interval noise covariance estimated from the full data, with the variance divided by the number of transits per visit (capped at two) and a 0.01~mag floor added in quadrature per component. This comparison has no explicit leakage term.

\begin{figure*}[t!]
\centering
\includegraphics[width=0.93\textwidth]{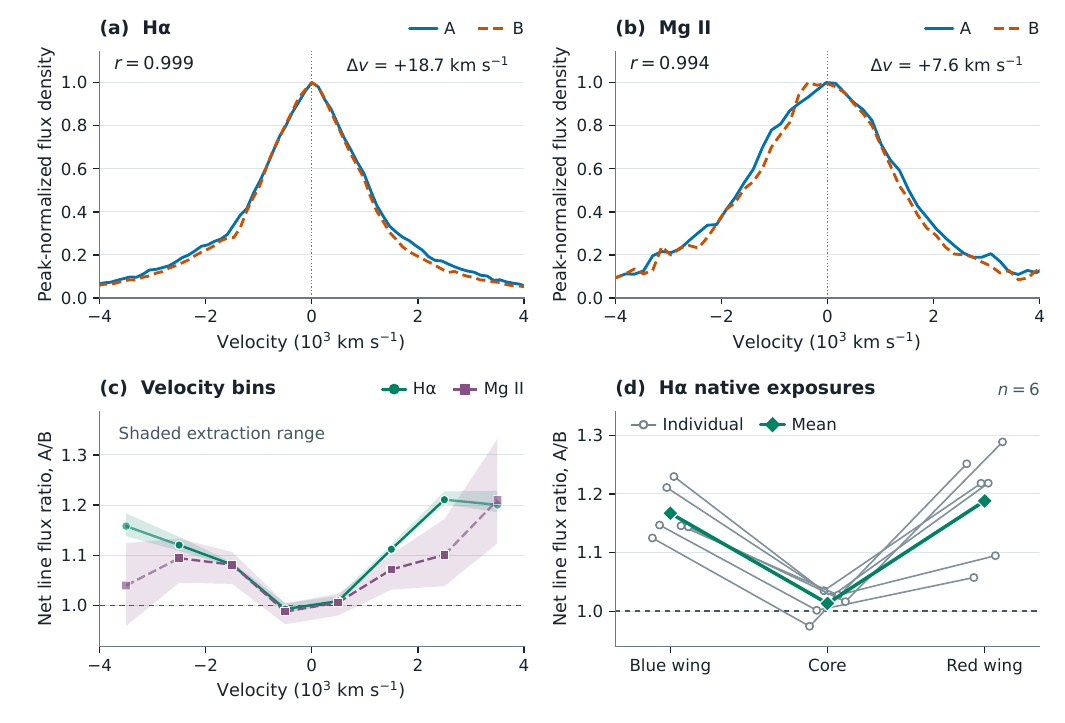}
\caption{Velocity profiles. (a, b) Peak-normalized \Ha\ and \MgII. The centroid differences compare broad-line profiles and need not trace systemic velocities. (c) A/B in 1000~\kms\ bins for $0\farcs19$ apertures. Shading spans extraction choices. (d) \Ha\ ratios in the core ($|v|<1000$~\kms) and wings ($2000<|v|<4000$~\kms) for six dithers at one epoch. Exposures 1, 6, and 9 are excluded because of microshutter leakage.\label{fig:vel}}
\end{figure*}

We fitted each model to the retained data and scored the withheld block by its conditional log density. Summed over four blocks, the gain for the shared process was 19.0 when predicting A and 13.1 when predicting B, in natural logarithms. The corresponding gains for J0749+2255 were 2.9 and 3.2. The folds share training data, so these scores are descriptive. For \J, the gains fell to 3.5 and 1.3 when both models included a common instrumental drift (0.10~mag rms, 400~day correlation time). Before correction, the field-star zero points had a standard deviation of 0.037~mag across the 13 visits. Field stars cannot constrain errors specific to close pairs. We measure no time delay.

\subsection{Flux Ratios and Line Profiles}\label{sec:lines}

Across the four lines in Table~\ref{tab:lines}, A/B falls from 1.63--1.86 in the continuum to 1.00--1.17 in the core (Figure~\ref{fig:spec}). The corresponding contrast is 0.46--0.59~mag. \citet{Shen2021} reported a similar contrast in the rest-frame ultraviolet. In each of the nine G235M exposures we extracted spectra directly from detector samples in two fixed bands across the IFU slices, correcting for the dither offsets. The \Ha\ contrast ranges from 0.50 to 0.60~mag without resampling onto a sky grid.

The \Ha\ photocenter moves $58.6\pm1.6$~mas toward B from continuum to core, compared with $60.1\pm0.8$~mas predicted by Equation~(\ref{eq:shift}). The \Hb\ and \MgII\ measurements agree with their predictions to within 5~mas. For \Hg, the measured shift spans 41--96~mas across extractions. The spatial moments and aperture ratios use the same photons.

The \Ha\ FWHM is about 2100~\kms, so our core includes substantial broad-line emission. Its ratio need not equal the macroscopic magnification ratio. We searched for a narrow \OIII~$\lambda5007$ component at the \Ha\ redshift in $0\farcs19$ apertures, adopting an observed dispersion of 220~\kms. We fitted the local continuum and \Hb\ wing and resampled the paired residuals in blocks of neighboring channels. Taking the largest $\max(0,F)+3\sigma_F$ over the tested backgrounds and block lengths gives aperture flux limits of $1.61\times10^{-17}$ and $1.46\times10^{-17}$~erg~s$^{-1}$~cm$^{-2}$ for A and B. The limits apply only to this template. Possible features near $-535$ and $+1000$~\kms\ lack a convincing $\lambda4959$ counterpart. We derive no \OIII\ flux ratio.

\begin{figure*}[t!]
\centering
\includegraphics[width=0.93\textwidth]{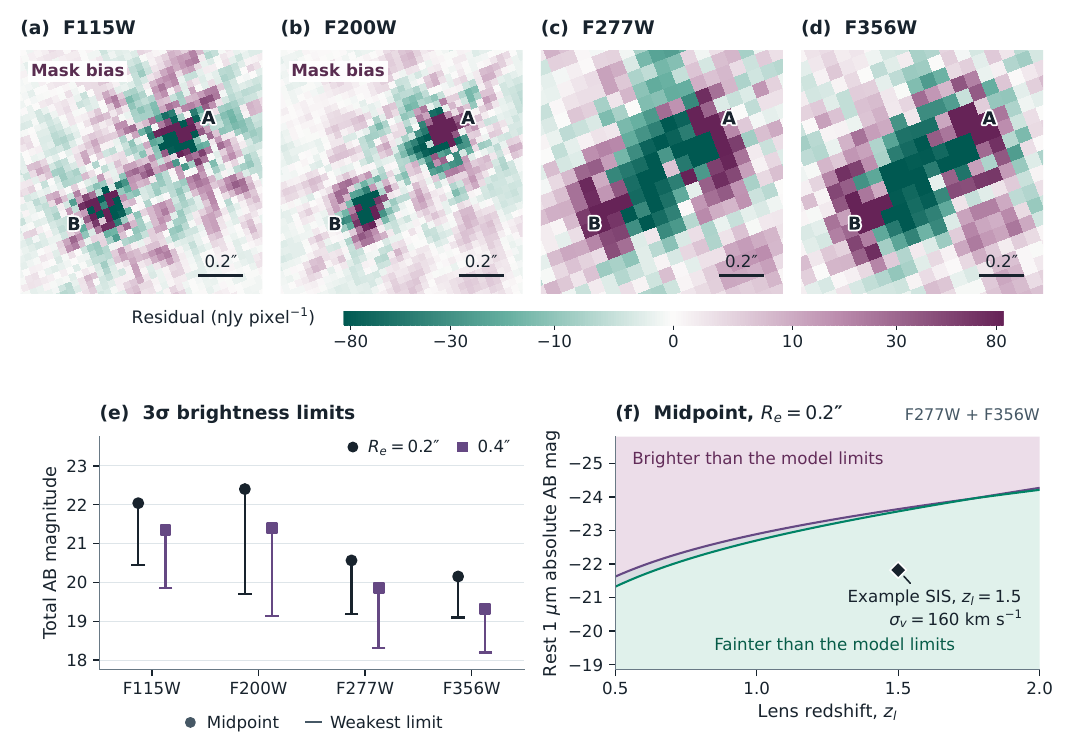}
\caption{NIRCam constraints on a deflector. (a--d) Residuals after subtracting two point sources and sky. North is up and east is left. Pixel rejection biases F115W and F200W. (e) Local $3\sigma$ total magnitude limits at the midpoint (symbols) and the weakest of 49 positions (ticks) for two galaxy sizes. The two short-wave bands are shown only for comparison. (f) The tighter of the F277W and F356W midpoint limits at rest-frame $1~\mu$m, for $R_e=0\farcs2$ and blackbodies at 4000 and 5000~K. The diamond shows the illustrative lens in Section~\ref{sec:deflector}.\label{fig:lens}}
\end{figure*}

The \Ha\ and \MgII\ profiles have similar shapes (Figure~\ref{fig:vel}). Their centroids differ by 19 and 8~\kms, respectively. The \Ha\ offset is only 0.15 spectral channel. For \Hb, shifting the red continuum window from 1.9985--2.0080 to 1.939--1.946~$\mu$m, where it overlaps the line wing, changes the offset from $+54$ to $+16$~\kms. We find no consistent velocity offset across the four lines.

The FWHM of A exceeds that of B by 4\% in \Ha\ and 7\% in \MgII. In each of the six exposures least affected by microshutter leakage, the mean of the two \Ha\ wing ratios exceeds the core ratio. The mean excess is 0.16 with a standard deviation of 0.05 across exposures. We refitted the spectra in $0\farcs19$ apertures using linear and quadratic continua, each with and without the broadened optical \ion{Fe}{2} template of \citet{Boroson1992} distributed with PyQSOFit \citep{Guo2018}. Among fits with combined sideband rms within 25\% of the minimum, the ratio integrated over both wings exceeds the core ratio by 0.115--0.152. This range samples one template family. In \MgII, raising the continuum by 2\% brings both wing ratios close to the core ratio.

\subsection{Limits on a Deflector}\label{sec:deflector}

We find no secure deflector. At the midpoint the fitted galaxy flux is negative by $2.2\sigma$ in F277W and $2.6\sigma$ in F356W, consistent with PSF oversubtraction. We set negative estimates to zero when computing upper limits and adopted the shallower result from two PSF treatments. When we injected galaxies with one PSF and fitted them with the other, the ratio of recovered to injected flux ranged from 0.79 to 1.27 in F277W and from 0.62 to 1.55 in F356W. We increased the flux limits where recovery fell below unity.

For $R_e=0\farcs2$, the midpoint $3\sigma$ limits are 20.57 and 20.15~mag in F277W and F356W (Figure~\ref{fig:lens}). They weaken to 19.87 and 19.33~mag for $R_e=0\farcs4$. For the smaller profile, the weakest limits within $0\farcs15$ of the midpoint are 19.18 and 19.09~mag. The position matters because the third component reported by \citet{Gross2025} lies near B.

A singular isothermal sphere (SIS) at $z_l=1.5$ producing the observed separation has an Einstein radius of $0\farcs229$, a velocity dispersion of 160~\kms, and a projected mass of $3.6\times10^{10}\,M_\odot$ inside that radius. For illustration we assign half this mass to stars, adopt a stellar mass-to-light ratio of unity in solar units at $1~\mu$m (approximating the Sun by a 5772~K blackbody), and extrapolate with the $R_e=0\farcs2$ profile. This gives $M_{1\,\mu{\rm m}}=-21.8$, about 1.8~mag fainter than the midpoint limit. The HST F814W limits of \citet{Shen2021} constrain lower-redshift lenses more strongly, subject to the adopted luminosity--dispersion relation and sensitivity to extended light.

\section{Discussion}\label{sec:disc}

The light curves provide the strongest evidence for lensing. With the additional requirement that $z>2.8$, \citet{Shen2021} estimated a probability of about 5\% that \J\ is lensed. They noted that this probability could be substantially higher if they had underestimated the number of lenses in their sample. We have not combined their estimate with the light curves to infer a posterior probability for \J.

The spectra admit both interpretations. A contrast of 0.5~mag corresponds to a difference of 0.2~dex in equivalent width, which two quasars could plausibly exhibit. Smooth broad lines can also correlate closely despite differences in width. In a lens, stars in the deflector can magnify the compact continuum source more strongly than the broad-line region \citep{Sluse2012}. The higher A/B ratio in the \Ha\ wings would then be consistent with higher-velocity gas originating in a more compact region \citep{Guerras2013}. A difference in intrinsic line widths could give a similar signature.

A single extinction law cannot readily explain the wavelength dependence. The broad-band A/B ratio is lower in F475W than in F814W \citep{Shen2021,Gross2025}. Reddening A would act in this direction, but the Balmer core ratios increase toward the blue, from 1.01 in \Ha\ to 1.17 in \Hg. Variations in the contribution of broad lines to the filters also matter. In particular, F475W includes Ly$\alpha$. The F160W ratio of $1.3\pm0.2$ \citep{Gross2025} is lower than the nearby NIRSpec continuum ratios. The observations were only 23 days apart. A comparison must account for the filter response and the treatment of host light.

The median interval between Gaia visits is 157.5~days. For the illustrative SIS at $z_l=1.5$, a macroscopic ratio of 1.17 would imply a delay of about 3~days, rising to about 11~days for a ratio of 1.7. Neither the lens redshift nor the macroscopic ratio is known. Monitoring that resolves both components on a cadence of days could test for a repeatable delay. Deeper imaging could also test whether a foreground galaxy at a position consistent with the image geometry can supply the required mass.

\section{Conclusions}\label{sec:conclusions}

The five years of correlated variability in \J\ are difficult to explain by light leakage or independent quasar variability under the models tested here. We favor the lens interpretation. The \Ha\ wing excess is consistent with differential microlensing, but the spectra alone do not distinguish a lens from two quasars. Without a measured delay or a secure deflector, the classification remains open. Estimates of the abundance of physical quasar pairs at small separations should allow for this uncertainty.

\begin{acknowledgments}
This work has made use of data from the European Space Agency (ESA) mission \textit{Gaia} (\url{https://www.cosmos.esa.int/gaia}), processed by the \textit{Gaia} Data Processing and Analysis Consortium (DPAC, \url{https://www.cosmos.esa.int/web/gaia/dpac/consortium}). Funding for the DPAC has been provided by national institutions, in particular the institutions participating in the \textit{Gaia} Multilateral Agreement.

This work is based in part on observations made with the NASA/ESA/CSA James Webb Space Telescope. The data were obtained from the Mikulski Archive for Space Telescopes at the Space Telescope Science Institute, which is operated by the Association of Universities for Research in Astronomy, Inc., under NASA contract NAS 5-03127 for JWST. The data from programs \#2654 and \#4204 are available in MAST under DOI~\dataset[10.17909/tjfa-k691]{https://doi.org/10.17909/tjfa-k691}.

The author used Claude (Anthropic), ChatGPT and Codex (OpenAI) to assist with data analysis, figure preparation, reference checks, and manuscript drafting and editing.
\end{acknowledgments}

\facilities{Gaia, JWST (NIRSpec, NIRCam)}

\software{Astropy \citep{Astropy2022}, JWST Calibration Pipeline \citep{Bushouse2026}, Matplotlib \citep{Hunter2007}, NumPy \citep{Harris2020}, PyQSOFit (iron templates only) \citep{Guo2018}, SciPy \citep{Virtanen2020}}

\end{document}